\documentclass[letter]{aa}  

\usepackage{natbib}
\bibpunct{(}{)}{;}{a}{}{,} 

\usepackage{graphicx}
\usepackage{txfonts}
\usepackage{lipsum}
\usepackage{subcaption}         
\usepackage{lscape}             
\usepackage{placeins}           
\usepackage{hyperref}
\hypersetup{
    colorlinks=true,
    citecolor=blue,
    linkcolor=red,
    filecolor=magenta,      
    urlcolor=cyan,
    }
\usepackage{array}     
\usepackage{float}

\begin{document}

    \title{Long secondary period of red supergiant Antares explained by a close interacting companion}
    
   \titlerunning{Pulsations and companion of red supergiant Antares}

%
%
%

   \author{D. Jadlovsk\'y\inst{1}\corrauth{jadlovsky@mail.muni.cz}        
          \and
          T. Granzer\inst{2}
        \and
         M. Weber\inst{2}
        \and
            L. Moln\'ar \inst{3,4,5}
        \and
            K. Lelkes \inst{3,5}
        \and
           K. Kravchenko \inst{6}
                \and
           A. K. Dupree \inst{7}
        \and L. Planquart \inst{8}
           \and
           J. Krtička \inst{1}
        }

   \institute{Department of Theoretical Physics and Astrophysics, Faculty of Science, Masaryk University, Kotl\'a\v rsk\'a 2, 61137, Brno, Czechia 
   \and Leibniz-Institut für Astrophysik Potsdam (AIP), An der Sternwarte 16, 14482 Potsdam, Germany
    \and
            Konkoly Observatory, HUN-REN CSFK, MTA Centre of Excellence, Konkoly-Thege Mikl\'os \'ut 15-17, 1121, Budapest, Hungary
        \and
             MTA–HUN-REN CSFK Lendület Stellar Pulsation Research Group, Konkoly-Thege Mikl\'os \'ut 15-17, 1121, Budapest, Hungary
        \and
            E\"otv\"os Lor\'and University, Institute of Physics and Astronomy, 1117 P\'azm\'any P\'eter s\'et\'any 1/A, Budapest, Hungary
      \and
            Max Planck Institute for Extraterrestrial Physics (MPE), Giessenbachstrasse 1, D-85748, Garching bei München, Germany
        \and
            Center for Astrophysics | Harvard \& Smithsonian, 60 Garden Street, MS-15, Cambridge, MA, 02138, USA  
        \and
            Department of Physics and Astronomy, Chalmers University of Technology, SE-412 96 Gothenburg, Sweden}

   \date{Received November 30, 2026}

 
  \abstract
   {}
   {The variability and multiplicity of red supergiants (RSGs) are poorly constrained. In recent years, Betelgeuse ($\alpha$ Ori) has revolutionized our view of RSGs through the Great Dimming event and the unexpected discovery of its close-by low-mass companion. In this work, we study Antares ($\alpha$ Sco A), the other closest RSG 
   and the primary component of the wide visual binary with $\alpha$ Sco B .
   }  
   {We employ high-cadence STELLA optical spectra of Antares, taken during 2020-2026. We determine the radial velocity (RV) using the tomographic method to study different atmospheric layers, and we analyze variability of spectral lines.}
   {Our RV measurements revealed low-amplitude short oscillations of $\sim 133.4 \: \rm d$ and $\sim 96.3 \: \rm d$ as the main pulsation modes, likely corresponding to first and second overtones. The atmospheric layers reveal a quiescent atmosphere compared to Betelgeuse, with no significant shocks over the past $\sim$ 6 yr. 
   Combining with the archival data, we report a long secondary period (LSP) of $ \sim 6.4 \: \rm yr$, most likely caused by a close-in companion on an eccentric orbit, and derive orbital parameters for the Antares Aa+Ab system.
   We detected an LSP-dependent H$\alpha$ variability, with the strongest absorption following the transit and the peak emission close to the periastron. Such strong H$\alpha$ variability is typical of VV Cephei RSG systems, confirming the existence of an interacting companion. Similar variations in other chromospheric lines point to a significant impact of the companion on the atmosphere of Antares A.}
   {
   Our results reveal a previously unknown close interacting companion to Antares A, establishing the system as a hierarchical triple. 
   Together with the recent discovery of a companion around Betelgeuse, this implies that neither of the two closest RSGs can be regarded as representative of a single-star RSG atmosphere.
   }
   

   \maketitle
   
    \nolinenumbers

\section{Introduction}
Red supergiants ($M_{\rm i} > 8 \: \rm M_{\odot}$) significantly contribute to dust production and chemical enrichment in galaxies through their winds and eventual core-collapse supernovae \citep{smartt09}, 
representing a critical point in the evolution of massive stars. However, our knowledge of the mass-loss process is poorly constrained, while recent studies suggest that winds may be insufficient to produce the observed amount of post-RSG and stripped SNe \citep{beasor22}. 
One explanation could be binary interaction, as the majority of massive stars form in multiple systems \citep{sana12}. 
However, there are only a few RSG systems with determined orbital parameters \citep[e.g.,][]{patrick24a}.

The prototypical RSG for investigating these phenomena has recently become Betelgeuse (HD 39801, $\alpha$ Ori, M1-2Iab). It underwent a historical Great Dimming event, suggesting episodic mass loss may be the key missing ingredient \citep[e.g.,][]{dupree20, montarg21}. The tomographic method \citep{alvarez00, kravchenko18} unveiled detailed atmospheric kinematics of Betelgeuse, demonstrating that this event was driven by powerful shocks propagating through the atmosphere \citep{kravchenko21, jadlovsky24}. In addition, its dominant pulsation mode changed after the Great Dimming from the fundamental mode (FM) of $\sim 400 \rm \: d $ to 
the first overtone (1O) of $\sim 200 \rm \: d $ \citep{macleod23}. 
Even more recently, the long secondary period (LSP) of $\sim 5.8 \: \rm yr$ has been associated with a low-mass close-by companion, predicted based on photometric, radial velocity (RV), and astrometric measurements \citep{goldberg24,macleod25}, and recently confirmed by direct imaging \citep{howell25, montarges26}.


In contrast, Antares ($\alpha$ Sco A, HD 148478, M1.5 Iab), the possible chromospheric twin of Betelgeuse \citep[e.g.,][]{harper26}, has received significantly less attention. While a common target for high-angular-resolution imaging \citep[e.g.,][]{ohnaka17, montarges17}, its variability is poorly constrained because of its low declination and closeness to the ecliptic, which complicates photometric and RV measurements. However, several studies have examined its variability and suggested a $5-7 \: \rm yr $ LSP, similar to that of Betelgeuse \citep{halm09, spencer28, kiss06, pugh13}. \citet{halm09} and \citet{spencer28} suggested that the LSP could be due to orbital motion, but \citet{pugh13} found it more likely to be associated with pulsations and convection rather than orbital motion. Shorter periods are less constrained due to typically low-cadence observations, but reported periods range between $\sim 100-300 \: \rm d$ \citep{smith89, pugh13b, oostra24, marici25}. Antares is also a wide visual binary with the B-dwarf companion $\alpha$ Sco B (HD 148479, B2.5 V) at $\sim 2.7''$ separation and with a likely orbital period of $\sim2600$ yr, precluding any significant effect on the RSG chromosphere \citep{reimers08, harper26}.


In this letter, we present high-cadence STELLA spectroscopy of Antares covering 6 years.
The letter is structured as follows. In Sect. \ref{chapter:observations}, we describe our observations and the tomographic method. In Sect. \ref{chapter:results}, we discuss our RV measurements and the spectroscopic variability. In Sect. \ref{chapter:conclusions}, we list the conclusions.

\section{Observations and methodology}
\label{chapter:observations}

We used observations of Antares from the Stellar Activity (STELLA) échelle spectrograph (SES) mounted on two fully robotic 1.2\,m telescopes at the Izanã Observatory in Tenerife, operated by AIP \citep{stella,stella_1}. The resolving power is $R\approx$55\,000 with a three{-}pixel sampling per resolution element and covers $390{-}880 \: \rm nm$ wavelength range. The visual companion, $\alpha$ Sco B, lies outside the STELLA aperture of $\sim 2''$ and therefore does not contribute to the observed spectra. 
Our sample consists of $\sim 555$ spectra (each consisting of 4-5 sub-exposures) since mid 2020, with the majority of observations taken between January and September. 
We reduced the data using the IRAF{-}based pipeline SESDR 
\citep{stella_2}. 

We determined the RVs using order{-}by{-}order cross{-}correlation function (CCF), reaching an RV precision of $ \sim 0.02 \: \rm km \, s ^{-1} $. We employ the same methodology as for analysis of STELLA spectra of Betelgeuse in \citet{jadlovsky24}, i.e., we use the same spectral template and set of tomographic masks from \citet{kravchenko21}. The tomographic method \citep{alvarez00, kravchenko18} lets us probe different layers of the stellar atmosphere and recover their velocity fields. We use five masks, probing reference optical depth $ \log{\tau_{0}} $ from 0 to -4.6, where C1 corresponds to the innermost layer, and C5 to the outermost layers. See \citet{kravchenko21} and \citet{jadlovsky24} for more details. 
Archival spectra used in this work are described in Appendix \ref{chapter:spectra}.


\section{Results and discussion}
\label{chapter:results}

\begin{figure}[t]
\centering
    \includegraphics[width=0.5\textwidth, keepaspectratio]{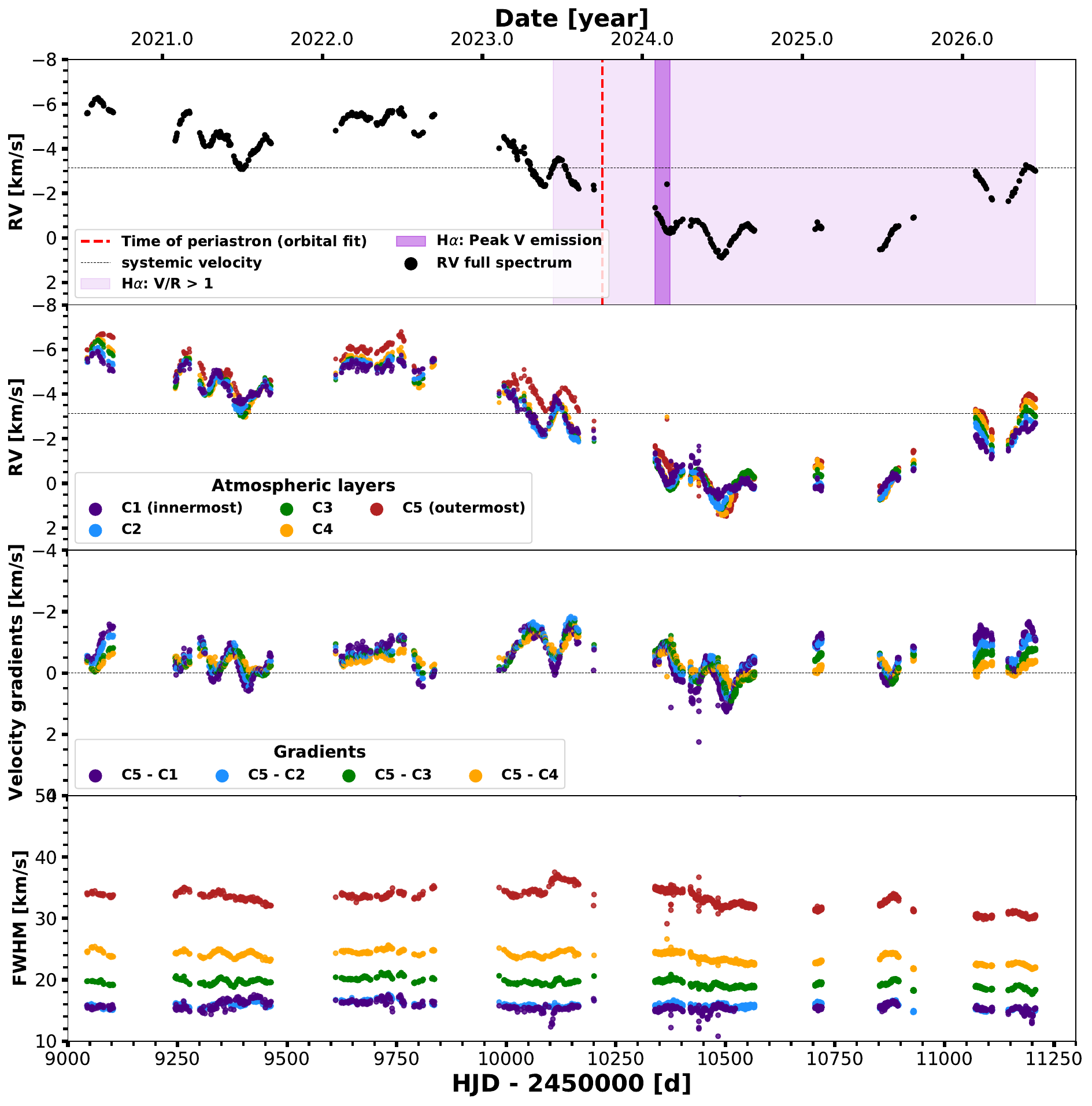}
    \caption{
    Variability of Antares from 2020 to 2026. 
    {\em First panel:}
    Radial velocity from the full spectrum. 
    The RVs show distinct short oscillations as well as the LSP. The epochs of the likely periastron (Appendix \ref{chapter:orbit}) and the strongest H$\alpha$ emission are also highlighted.
    {\em Second panel:}
    Radial velocity from the tomographic masks (from C1 to C5), showing kinematics of the atmospheric layers.
    {\em Third panel:}
    Velocity gradients. No major expansion or contraction is present
    {\em First panel:}
    The FWHMs determined from the CCFs. No significant FWHM increase due to shocks was detected, compared to Betelgeuse \citep{jadlovsky24}.
    }
    \label{fig:rvs}
\end{figure}

In Fig. \ref{fig:rvs}, we show the variability of Antares based on our determined RVs. The first and second panels show the RVs based on the full template, and based on the tomographic masks, respectively. Compared to the large-amplitude pulsations (up to $ \sim 5 \: \rm km \, s ^{-1} $) of Betelgeuse \citep{jadlovsky24}, the RV variability is characterized by low-amplitude ($ \sim 1-2 \: \rm km \, s ^{-1} $) short oscillations, 
with minima/maxima timings between $\sim 70 \, \rm d$ and $\sim 120 \, \rm d$. 
Similar variations were also reported by \citet{pugh13b}. Meanwhile, a longer RV trend due to LSP is clearly present, with our data approximately covering one LSP cycle. The third and fourth panels show the velocity gradients and the full width at half maximum (FWHM), respectively. 
Compared to Betelgeuse, velocity gradients and FWHM do not show any significant changes.
This indicates that the atmosphere of Antares is more quiescent compared to Betelgeuse, with no significant velocity gradients or shocks observed over the past 6 years. 

We analyzed the mode content of Antares (see Appendix \ref{chapter:pulsations}). The periodogram (Fig. \ref{fig:periods}) based on the STELLA RVs shows an LSP of $\sim 6 \, \rm yr$. 
After subtracting the LSP to increase the signal of the shorter oscillations and remove the aliasing, we find clear oscillations of $216 \pm 13 \: \rm d$, $133 \pm 11 \: \rm d$, and $97 \pm  2 \: \rm d$, which we identify as pulsation modes of Antares.
Most likely, these periods represent the fundamental mode, first overtone, and second overtone (2O), while the overtones appear to be the dominant modes of pulsation (see short-term RV variations in Fig. \ref{fig:rvs}). 
Comparing these periods and their ratios (1O/FM $\sim 0.6$ and 2O/1O $\sim 0.7$) to the pulsation models \citep[e.g.,][]{guo02, joyce20} clearly suggests that Antares is smaller and less massive than Betelgeuse. Indeed, Antares shows variations closer to those of KQ Pup, which has $ M \sim 10 \: \rm M_\odot$ \citep{jadlovsky26b}.

The presence of the LSP is indicative of a possible low-mass companion \citep[e.g.,][]{goldberg24, macleod25}. The long-term RV variations of Antares were hypothesized to be caused by a companion, 
but \citet{pugh13} considered that scenario unlikely. 
Inspired by the latest discoveries, we also consider the existence of a possible companion, Antares Ab, and determine new orbital parameters using STELLA RVs, including the archival RV data from \citet{pugh13b} and \citet{oostra24}. We find that the RV data clearly fold together by the LSP (Fig. \ref{fig:rvs_archival}), suggesting an eccentric orbit. Namely, the RV fit yields an orbital period of $P = 2324.5^{+9.4}_{-9.9} \: \rm d$ ($\sim 6.4 \: \rm yr$) and eccentricity $e= 0.24^{+0.02}_{-0.02}$ (see Table \ref{table:table_params}), similar to the original solution from \citet{pugh13}, who found $P \sim 2167 \: \rm d$ and $e\sim 0.3$. We also obtain mass function $f(M)=0.0033 \: \rm M_\odot$, which, assuming $ M_{\rm Aa} \sim 10 \: \rm M_\odot$ for the RSG, yields $M_{\rm Ab} \sin(i) \sim 0.7 \: \rm M_\odot $. More details are available in Appendix \ref{chapter:orbit}, including a probability distribution of the main parameters (Fig. \ref{fig:emcee}).

\begin{figure}[t]
\centering
    \includegraphics[width=0.5\textwidth, keepaspectratio]{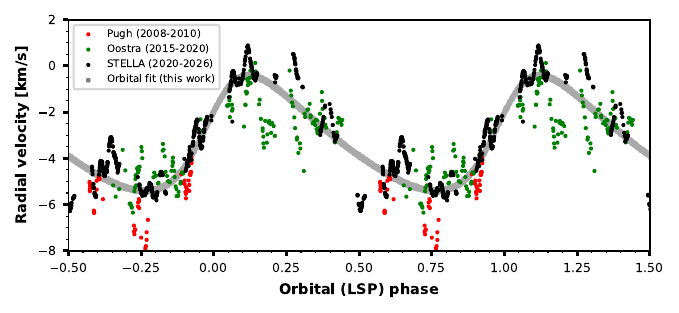}
    \caption{
    Orbital fit (gray line) to STELLA RVs and archival data from \citet{pugh13b} and \citet{oostra24}.
    Phased by the orbital period (LSP). See Appendix \ref{chapter:orbit} for more details.
    }
    \label{fig:rvs_fit}
\end{figure}

\begin{figure}[t]
    \includegraphics[width=0.5\textwidth, keepaspectratio]{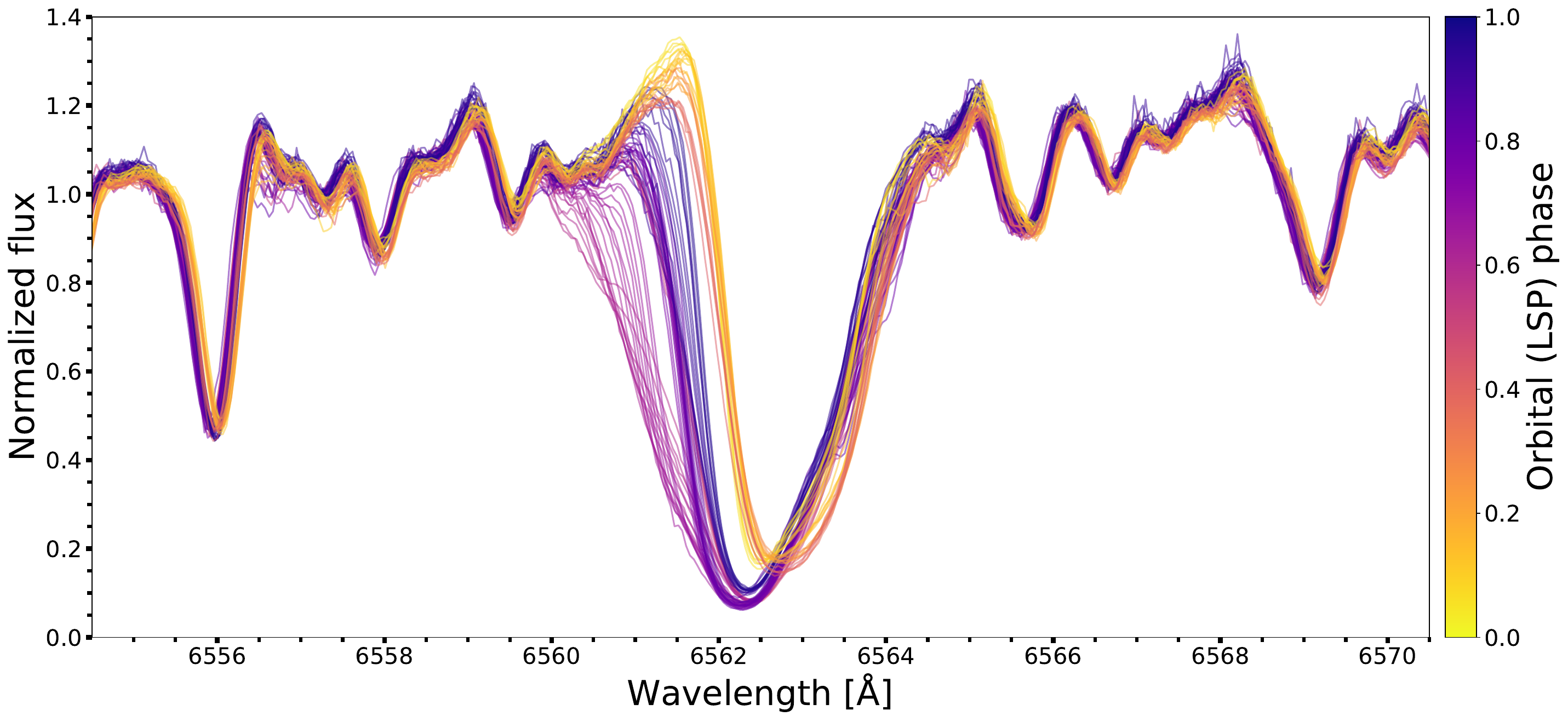}
    \includegraphics[width=0.5\textwidth, keepaspectratio]{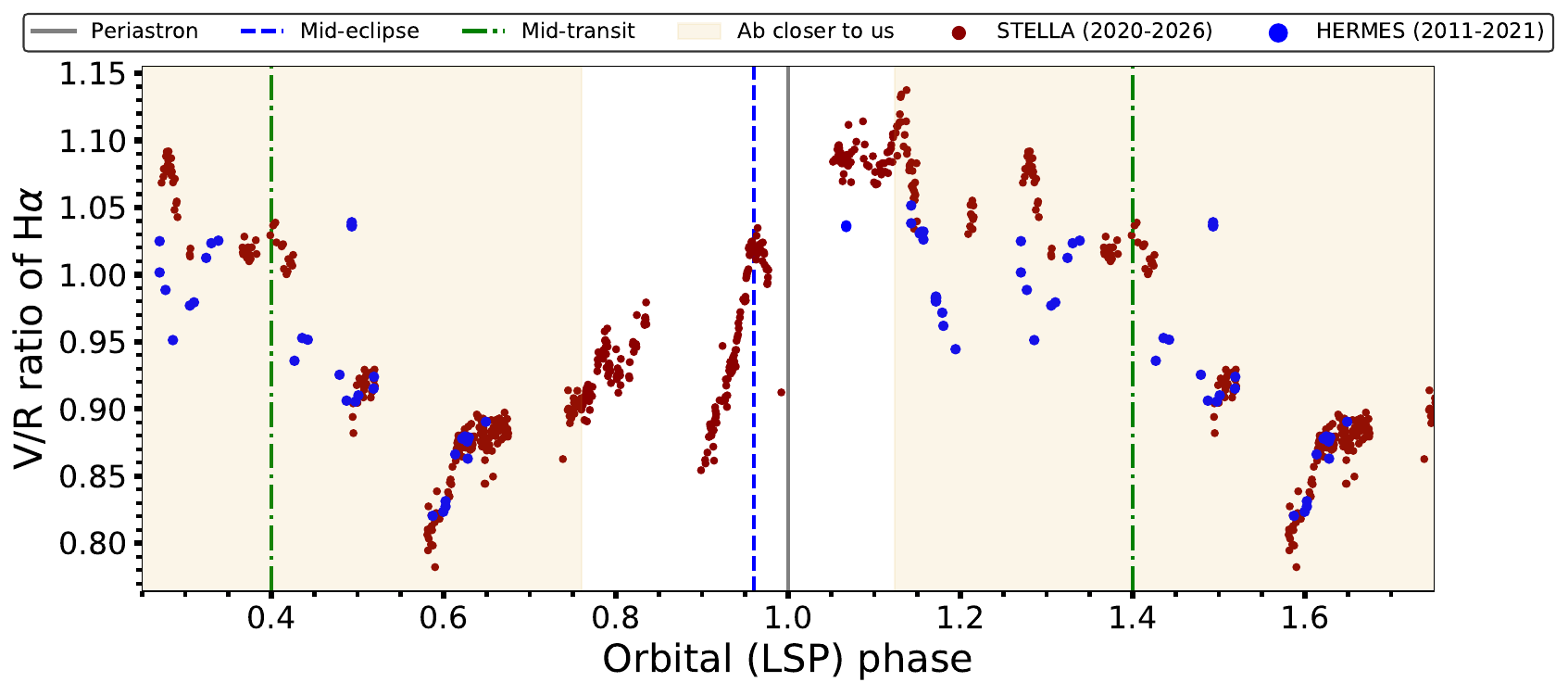} 
    \caption{
    {\em Upper panel:} H$\alpha$ variability in the STELLA spectra, color-coded by the observing date. The blue-shifted emission reaches a maximum in 2024, preceded by strong absorption. Other (photospheric) lines in the plot do not show such variability, and only show RV shifts due to pulsations and the LSP. See additional spectra and comparison to Betelgeuse in Appendix \ref{chapter:spectra}.
    {\em Lower panel:} H$\alpha$ V/R ratios (including HERMES data, see Appendix \ref{chapter:spectra}), showing strong LSP-dependent variations. 
    }
    \label{fig:balmer_alpha}
\end{figure}

To confirm or rule out the LSP companion, we also analyzed the spectral variability of chromospheric lines (Balmer lines, \ion{Na}{i} doublet, \ion{K}{i} doublet, and \ion{Ca}{ii} triplet). 
We discovered significant profile variability correlated with the LSP phase.
Namely, in Fig. \ref{fig:balmer_alpha}, H$\alpha$ (as well as the aforementioned lines; see Figs. \ref{fig:antares_spectra} and \ref{fig:res}) showed an emission component in the blue wing between 2023 and 2025, peaking between February and March 2024, preceded by excess absorption during 2020 and 2022.
Such Balmer emission variability is not expected for RSGs, unless they are interacting binaries. The well-known interacting RSG binaries (VV Cephei type, \citealt{cowley69}), 
with likely massive B-type main-sequence companions, show strong orbital phase-dependent Balmer emission components, e.g., VV Cep \citep{pollmann20}, KQ Pup \citep{jadlovsky26b} and WOH G64 \citep{munoz24}. In these interacting systems, 
the strongest emission (typically blue-shifted) is reported near the periastron. Indeed, the ratios between the violet and red emission peaks (V/R ratio) turn from $<1$ to $>1$ just at the time of the likely periastron (October 2023), and the maximum emission was reached a few months later (see the first panel in Fig. \ref{fig:rvs}). 
Furthermore, during 2024-2026, Antares Ab would be in front of Antares Aa, confirming that the emission can be associated with the companion, while during the periastron (October 2023), the companion was coming out of eclipse, possibly explaining the time delay between the periastron and the strongest emission.
This correlation between the H$\alpha$ emission variability and the orbital configuration in related epochs confirms the existence of Antares Ab and its relation to the LSP.

Notably, such strong Balmer line variability is not reported for Betelgeuse, which hosts a low-mass companion (see comparison to spectra of Betelgeuse in Fig. \ref{fig:betelgeuse_spectra}). However, \citet{Dupree-2026} reported an LSP-dependent variability of Betelgeuse for chromospheric lines in the UV, with the V/R ratio decreasing (due to blue-shifted absorption) following the transit. This is similar to our reported H$\alpha$ absorption excess following the transit (see Fig. \ref{fig:balmer_alpha}); therefore, our observations are consistent with the trailing wake hypothesis by \citet{Dupree-2026} and \citet{planquart26}. Nonetheless, Antares shows a stronger spectroscopic variability than Betelgeuse, which could be due to stronger binary interaction and the related circumstellar absorption, but could also be due to a more favourable orientation of the orbit. 
The companion of Betelgeuse was directly detected by \citet{montarges26} using a continuum filter near H$\alpha$, likely enabled by light of the RSG scattered by the bow shock of the companion, as hypothesized by \citet{goldberg26}. Shocks could play a role in the strong H$\alpha$ emission variability in the Antares system, especially considering the eccentricity. 

\begin{figure}[t]
    \includegraphics[width=0.5\textwidth, keepaspectratio]{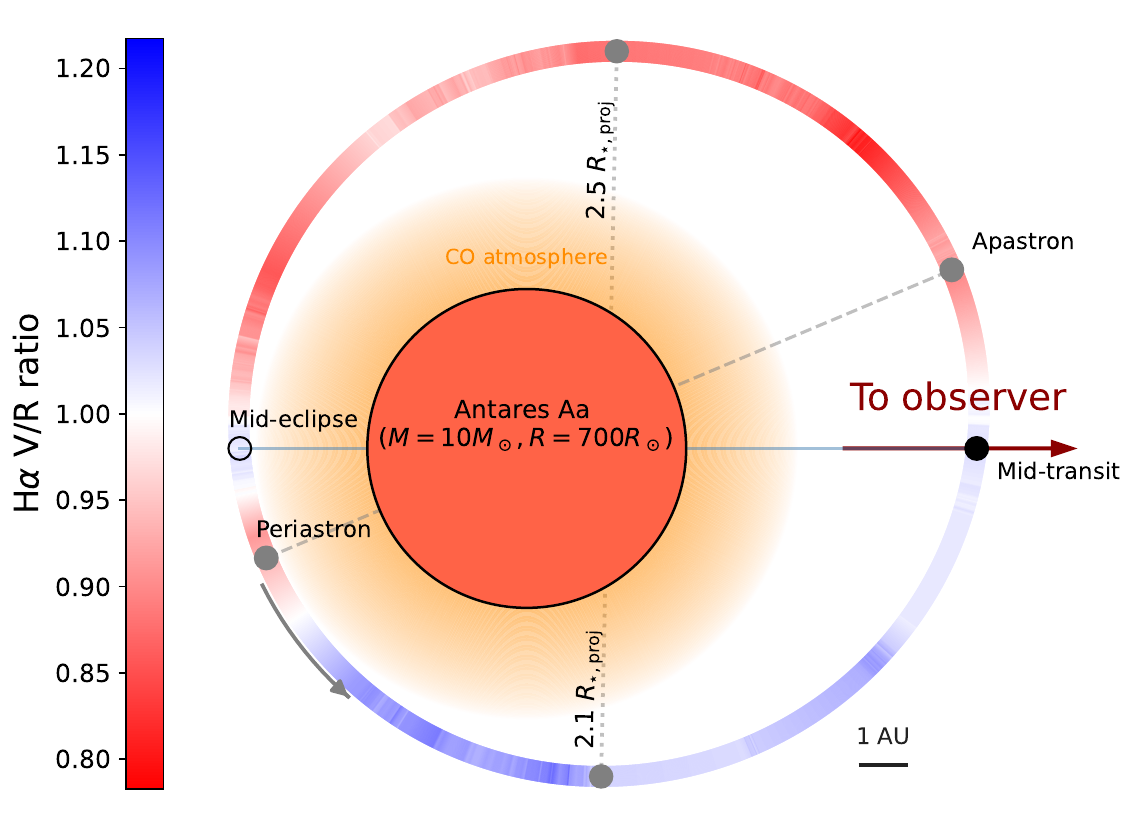}
    
    \caption{
    Schematic orbital configuration of the Antares inner binary Aa+Ab, with the orbit colored by H$\alpha$ V/R ratios from Fig. \ref{fig:balmer_alpha}. Notably, this demonstrates the strongest absorption following the transit due to a trailing wake, a fast V/R increase due to the eclipse of the companion, and emission after periastron. The maximum projected separations are highlighted, as well as the CO extended atmosphere of $\sim 1.7 \: R_\star$ \citep{ohnaka17}. The inclination and longitude of the ascending node are unknown.
    }
    \label{fig:schematic}
\end{figure}

In VV Cephei RSG systems, H$\alpha$ emission is likely to originate in the circumcompanion accretion disk, with mass transfer expected to be driven by wind Roche-lobe Overflow \citep[RLOF,][]{mohamed07, jadlovsky26b}, 
but it could also be due to the ionization of the circumstellar environment by the hot star, or shocks due to interaction with the surrounding environment \citep[e.g.,][]{munoz24}. 
For Antares, H$\alpha$ V/R ratios showed a very fast increase and decrease near the eclipse (Fig. \ref{fig:balmer_alpha}), with the peak exactly correlated with the determined eclipse timing (also see Fig. \ref{fig:schematic}). This supports the accretion disk scenario (as well as our orbital solution), as such strong V/R variability near eclipse was also reported for VV Cep and KQ Pup \citep{pollmann20, jadlovsky26b}, where it is likely caused by blue- and red-shifted parts of the disk coming in and out of the eclipse. If the V/R variability above is indeed due to a (partial) eclipse, that would constrain the orbital inclination to $i \gtrsim  65 ^{\circ}$ (from the geometrical eclipse requirement of $\cos(i) < \frac{R_1 + R_2}{a}$). Using our orbital solution, the estimated masses ($ M_{\rm Aa} \sim 10 \: \rm M_\odot$ and $M_{\rm Ab} \sim 0.7 \: \rm M_\odot $), the likely RSG radius of $680-700 \: \rm R_\odot$ \citep[e.g.,][]{ohnaka17, montarges17} and the periastron separation of $\sim 1230 \: \rm R_\odot$ ($\sim 1.8 \: R_\star$), the RSG would nearly fill its Roche lobe of $\sim 740 \: \rm R_\odot$ at periastron. Thus, mass transfer may be feasible via direct RLOF, or due to accretion from its extended atmosphere via wind-RLOF \citep{jadlovsky26b}. 
A schematic overview of the system and the orbital phase-dependent H$\alpha$ variability is presented in Fig. \ref{fig:schematic}.


\section{Conclusion}
\label{chapter:conclusions}

Our long-term high-cadence optical STELLA spectroscopy unveiled the complex variability of Antares, one of the closest RSGs, which, along with Betelgeuse, is often considered a best-studied and typical RSG. We demonstrate that the main modes of pulsation are clear low-amplitude oscillations of $133 \pm 11 \: \rm d$ and $97 \pm  2 \: \rm d$, likely corresponding to the first and second overtones, while a possible FM of $216 \pm 13 \: \rm d$ was also detected. Such pulsation properties suggest Antares is a less massive RSG compared to Betelgeuse. The tomographic analysis revealed a quiescent atmosphere compared to Betelgeuse, with no major velocity gradients and shocks, suggesting that large-amplitude pulsations are required for driving the episodic mass loss events. We also found the LSP of $\sim 6.4 \: \rm yr$ (similar to \citealt{pugh13}). 

We investigated whether the LSP could be caused by a companion and derived orbital parameters. STELLA spectra reveal strong variability in chromospheric lines (Balmer lines, \ion{Na}{i}, \ion{K}{i}, and \ion{Ca}{ii}), indicating that Antares A is not a chromospheric twin of Betelgeuse. Namely, H$\alpha$ showed the strongest absorption after the transit of the companion, while it showed the peak blue-shifted emission between 2023 and 2025, near the periastron. Such orbital phase-dependent Balmer emission is characteristic of VV Cephei RSG interacting systems \citep[e.g.,][]{cowley69, jadlovsky26b} and thus we conclude that Antares A hosts an interacting close companion, Antares Ab, which has gone undetected so far, adding Antares systems to the newly discovered RSG triple systems \citep{jadlovsky26b}. Our results suggest that the H$\alpha$ emission component may be intrinsic to the companion, while the variable absorption along our line of sight (blue-shifted) is consistent with the trailing wake hypothesis by \citet{Dupree-2026} as the explanation for the LSP mechanism. 


Our results demonstrate the necessity for high-cadence and high-resolution spectroscopic studies of RSGs, to study their short-term variability and multiplicity. 
Preliminary high-cadence SMEI photometry of Antares suggests a phase offset between the RV and light curve similar to the LSP observed in Betelgeuse \citep{lelkes26}; a full analysis will be presented in a forthcoming study.
The companion, Antares Ab, may also be detectable using high-angular-resolution techniques \citep[e.g.,][]{montarges26}. Based on our orbital solution, the next largest separation is expected in August 2028 and November 2030 (expected separation shown in Fig. \ref{fig:schematic}). 


\begin{acknowledgements}

     DJ and JK were partially supported by grant GA \v{C}R 25-15910S.

     This research was supported by the Hungarian Research, Development and Innovation Office (NKFIH) through the `SeismoLab' KKP-137523 \'Elvonal grant and by the LP2025-14/2026  Lend\"ulet grant of the Hungarian Academy of Sciences. K.\,L.\ was supported by the undergraduate research assistant program of Konkoly Observatory and by the EKÖP-26 university research scholarship program of the Ministry of Science and Technology of Hungary from the source of the National Research, Development and Innovation Fund.

    Based on data obtained with the STELLA robotic telescopes in Tenerife, an AIP facility jointly operated by AIP and IAC.


\end{acknowledgements}

%

\bibliographystyle{bibtex/aa} 
\bibliography{bibliography} 

\begin{appendix}
\nolinenumbers





\section{Additional spectra and comparison to Betelgeuse}
\label{chapter:spectra}
\begin{figure}[thbp]
    \includegraphics[width=0.5\textwidth, keepaspectratio]{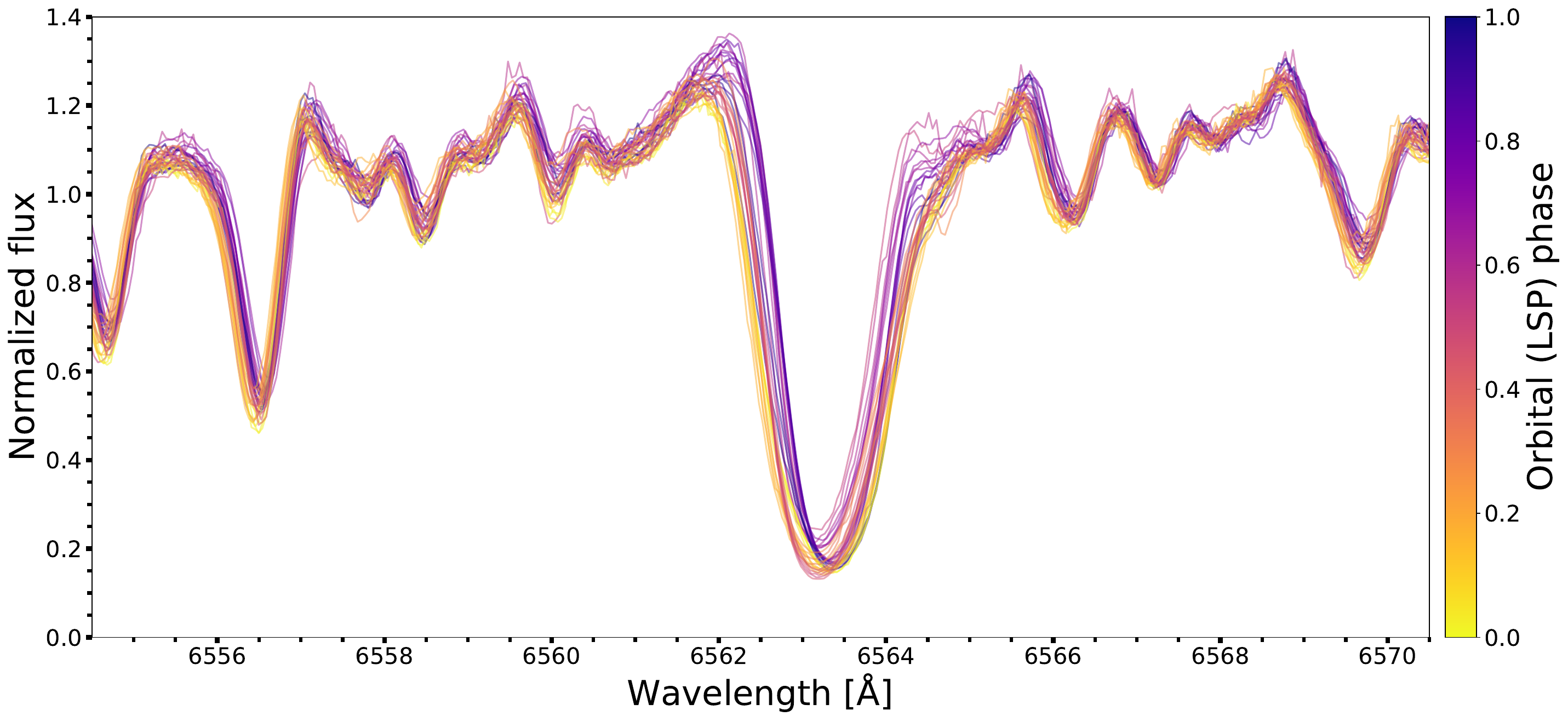}
    \includegraphics[width=0.5\textwidth, keepaspectratio]{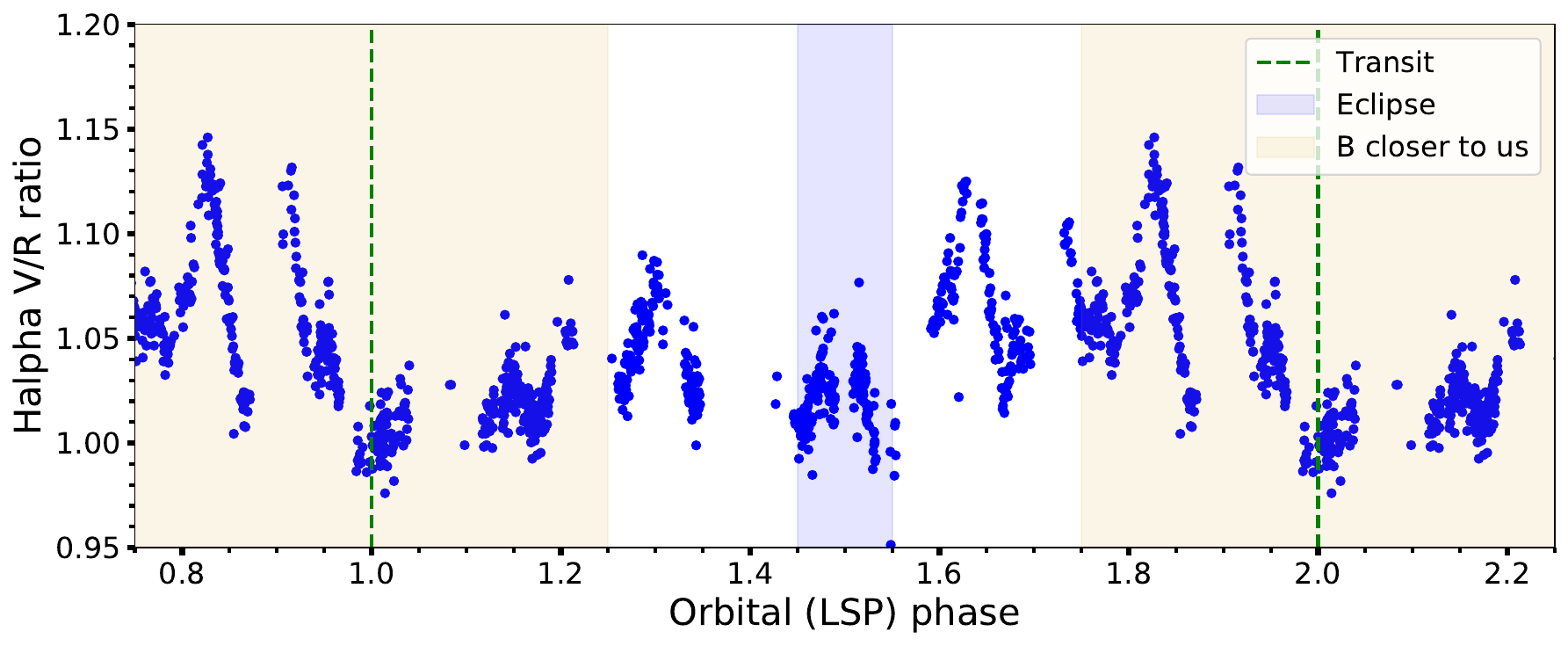}
    \caption{
    The same as Fig. \ref{fig:balmer_alpha}, but for H$\alpha$ variability of Betelgeuse, covering a similar time span as our Antares spectra, from mid 2020 to 2026, i.e., covering approximately one LSP cycle. Ephemeris based on \citet{macleod25} (with transit at phase zero). The V/R ratios suggest similar variations to Antares, but with much weaker strength. Such H$\alpha$ variability was not reported in previous studies and shows a steep decrease during transit, followed by a gradual increase in V/R ratios until the next transit. No clear periastron event can be detected, which would agree with a circular orbital solution for Betelgeuse \citep{goldberg24, macleod25}. 
    The shorter variations correspond to higher-overtone pulsations of $\sim 200 \rm \: d$ of Betelgeuse following the Great Dimming \citep[see, e.g., ][]{macleod23}.  }
    \label{fig:betelgeuse_spectra}
\end{figure}

\begin{figure}[thbp]
    \includegraphics[width=0.5\textwidth, keepaspectratio]{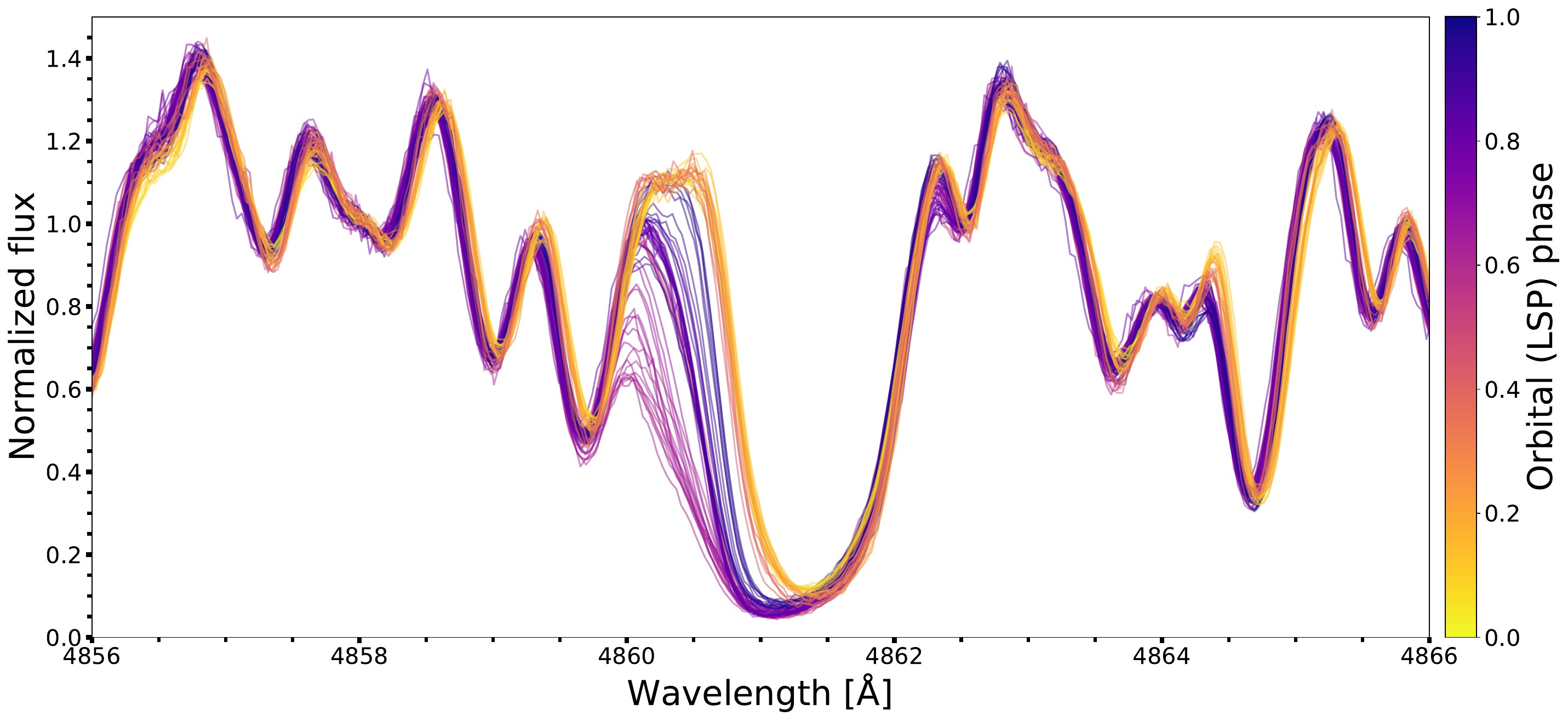}
    \includegraphics[width=0.5\textwidth, keepaspectratio]{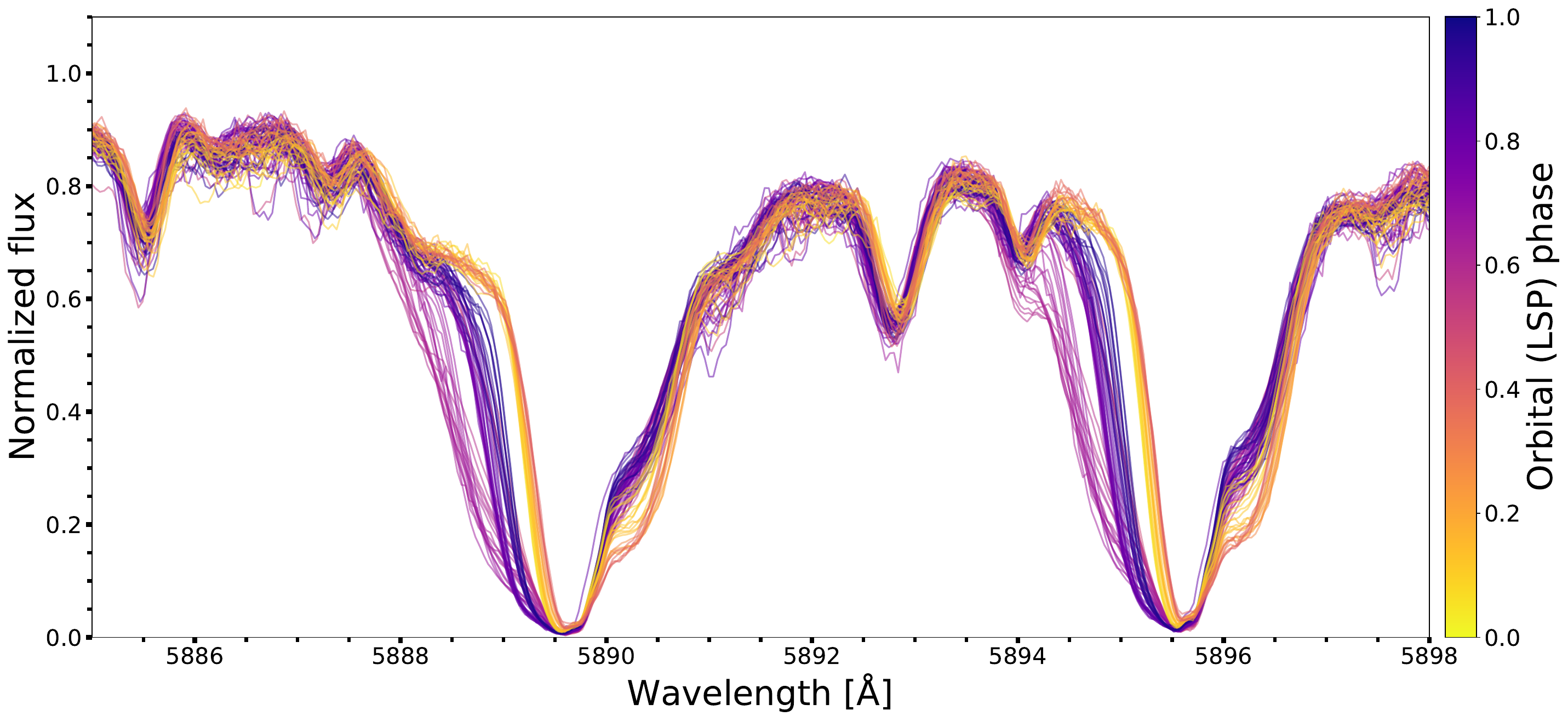}
    \includegraphics[width=0.5\textwidth, keepaspectratio]{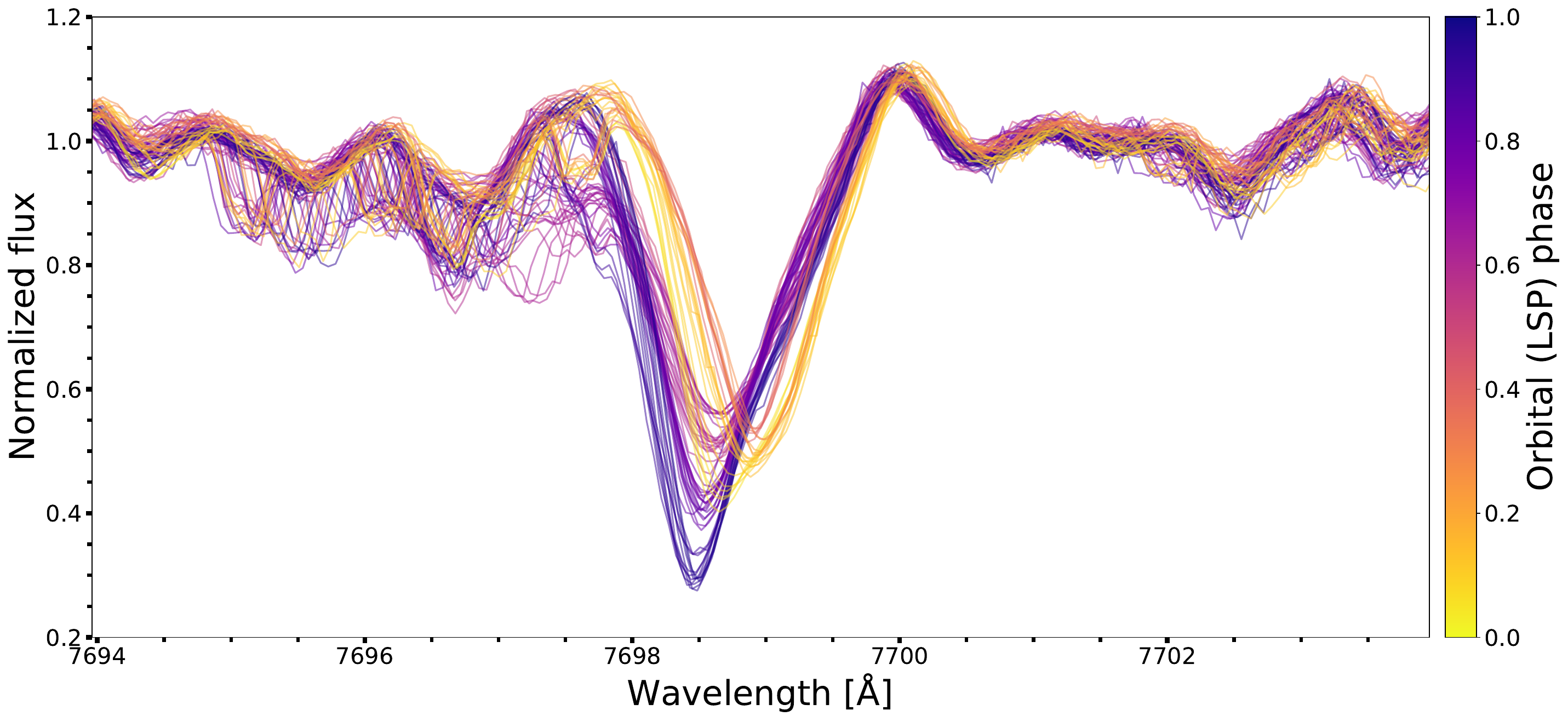}
    \includegraphics[width=0.5\textwidth, keepaspectratio]{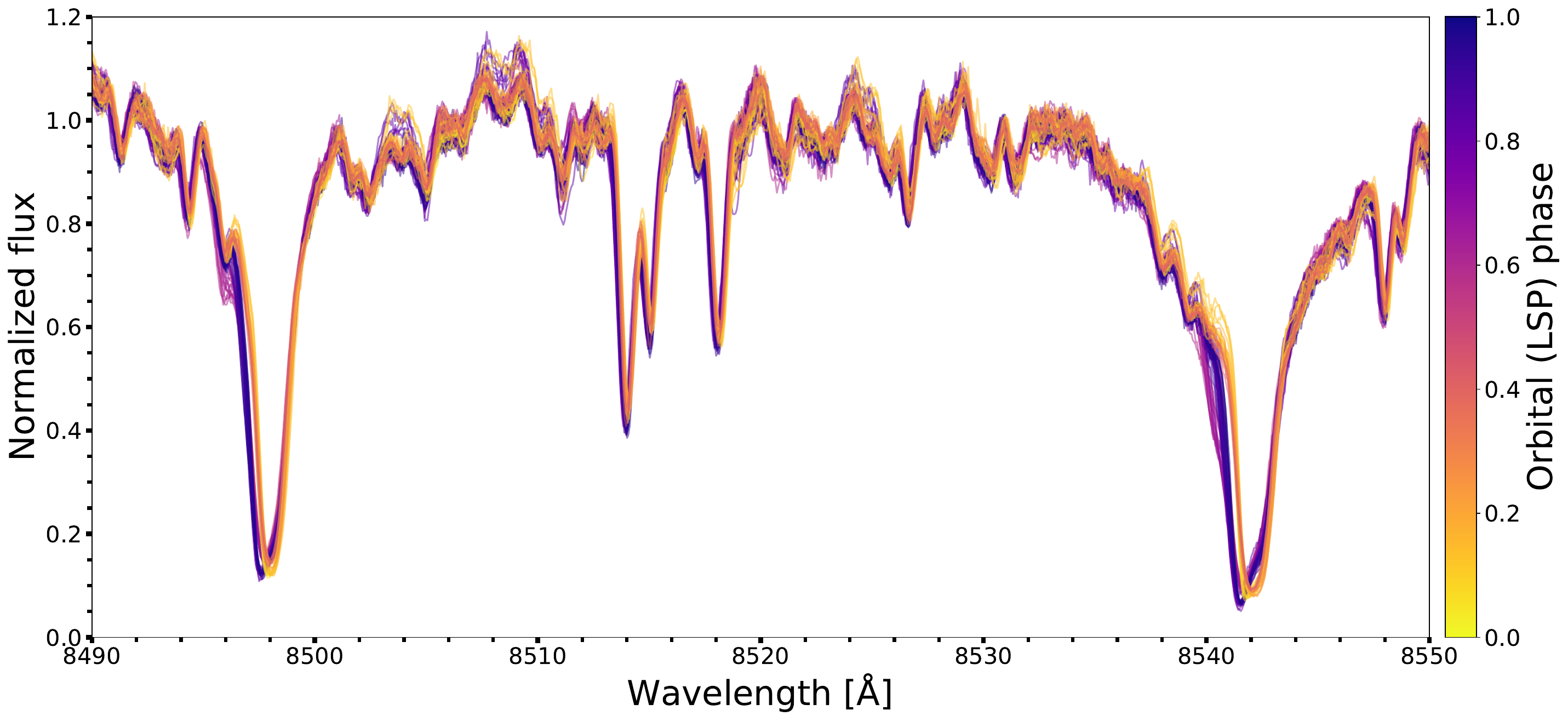}
    \caption{Spectroscopic variability of additional chromospheric lines of Antares (2020-2026), continued from Fig. \ref{fig:balmer_alpha}. 
    From top to bottom: H$\beta$ ($4861 \: \rm \AA$), \ion{Na}{i} doublet ($5890 \: \rm \AA$, $5896 \: \rm \AA$), \ion{K}{i} doublet ($7699 \: \rm \AA$), and \ion{Ca}{ii} triplet ($8498 \: \rm \AA$, $8542  \: \rm \AA$). Spectra are color-coded by MJD. Dynamical spectra are shown in Fig. \ref{fig:res}.} 
    \label{fig:antares_spectra}
\end{figure}

\begin{figure}[htbp]
    \includegraphics[width=0.5\textwidth, keepaspectratio]{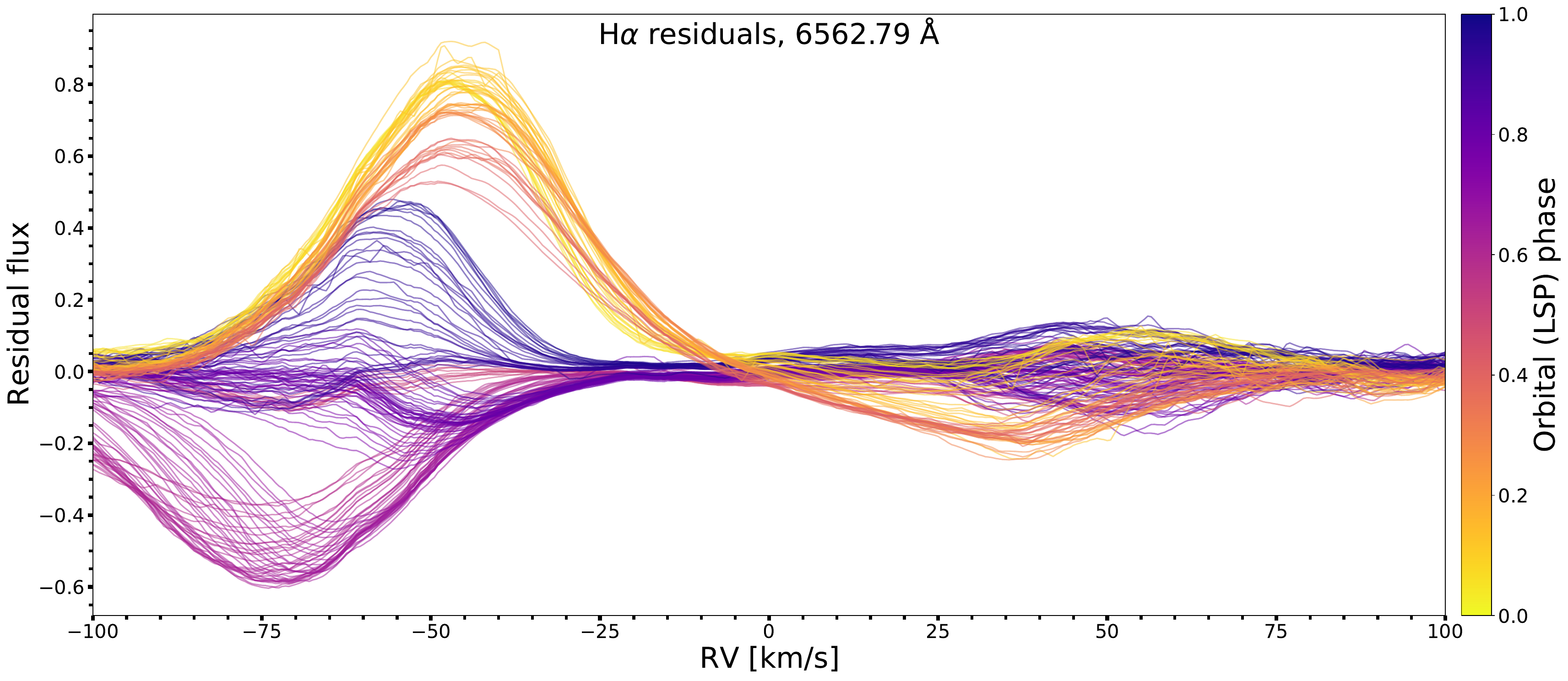}
    \caption{
    Residual STELLA spectra showing the H$\alpha$ variability, but with the mean spectrum subtracted, revealing the variable absorption and emission components. Lines are color-coded corresponding to the date. The spectrum reveals that between the start and end of our monitoring, the absorption component at $ \sim -70 \: \rm km \, s ^{-1} $ changed to an emission component at $ \sim -45 \: \rm km \, s ^{-1} $.}
    \label{fig:res_appendix}
\end{figure}

\begin{figure}[thbp]
 
    \includegraphics[width=0.24\textwidth, keepaspectratio]{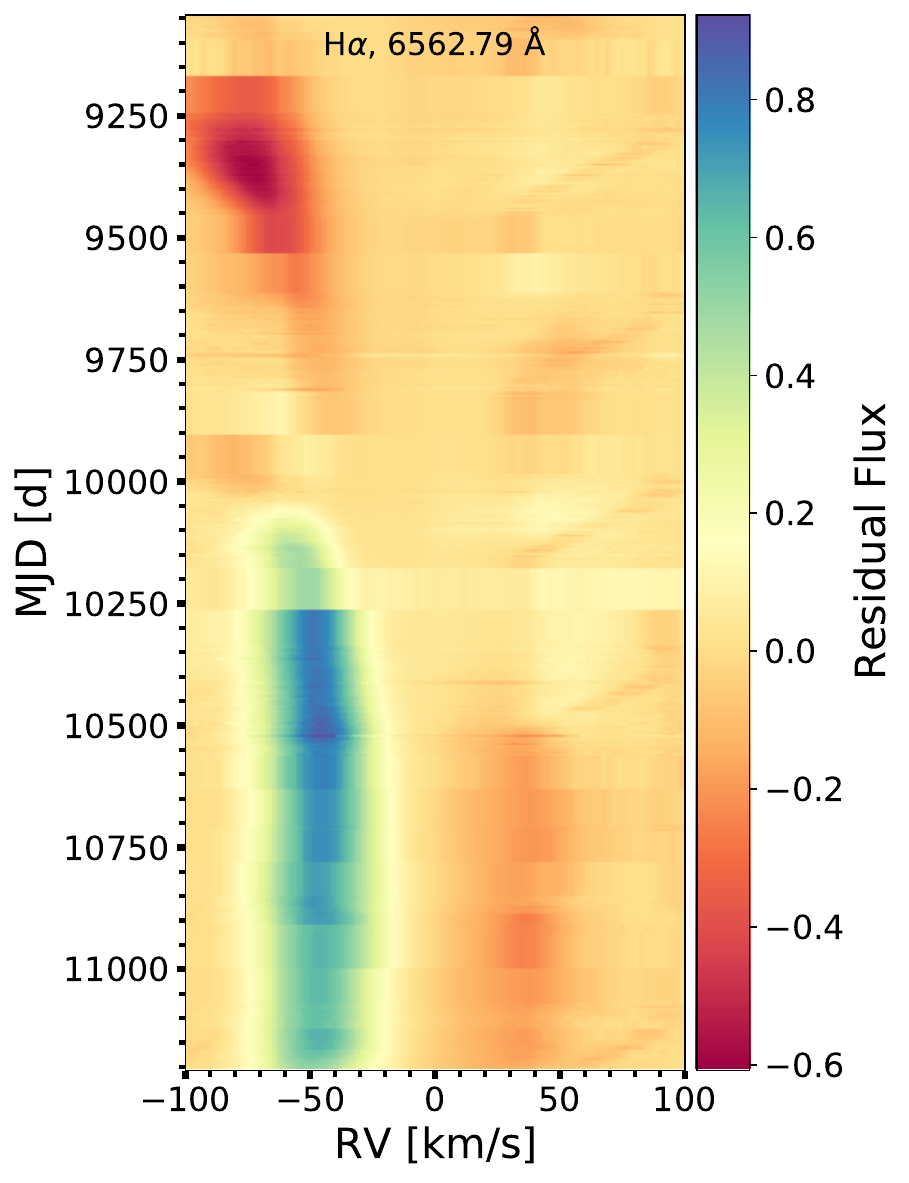}
    \includegraphics[width=0.24\textwidth, keepaspectratio]{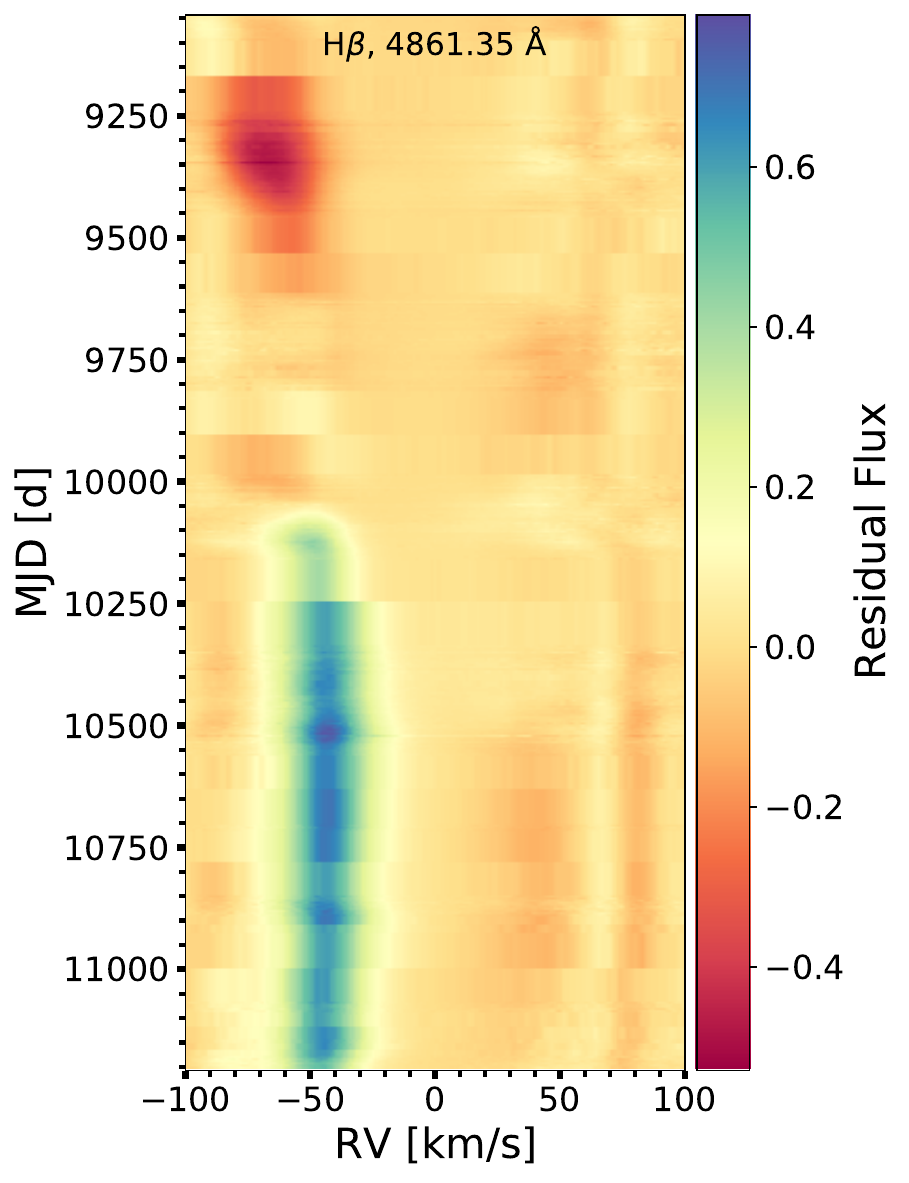}
    \includegraphics[width=0.24\textwidth, keepaspectratio]{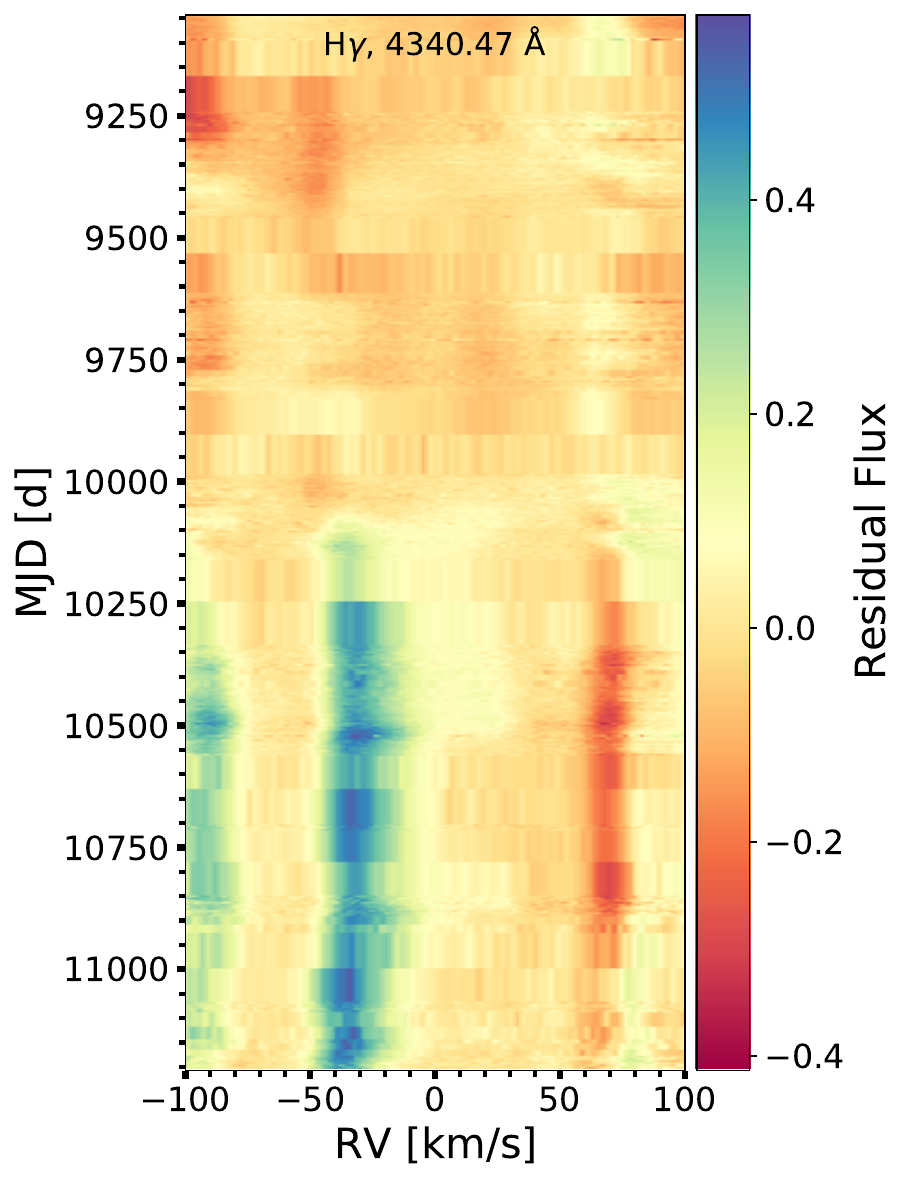}
    \includegraphics[width=0.24\textwidth, keepaspectratio]{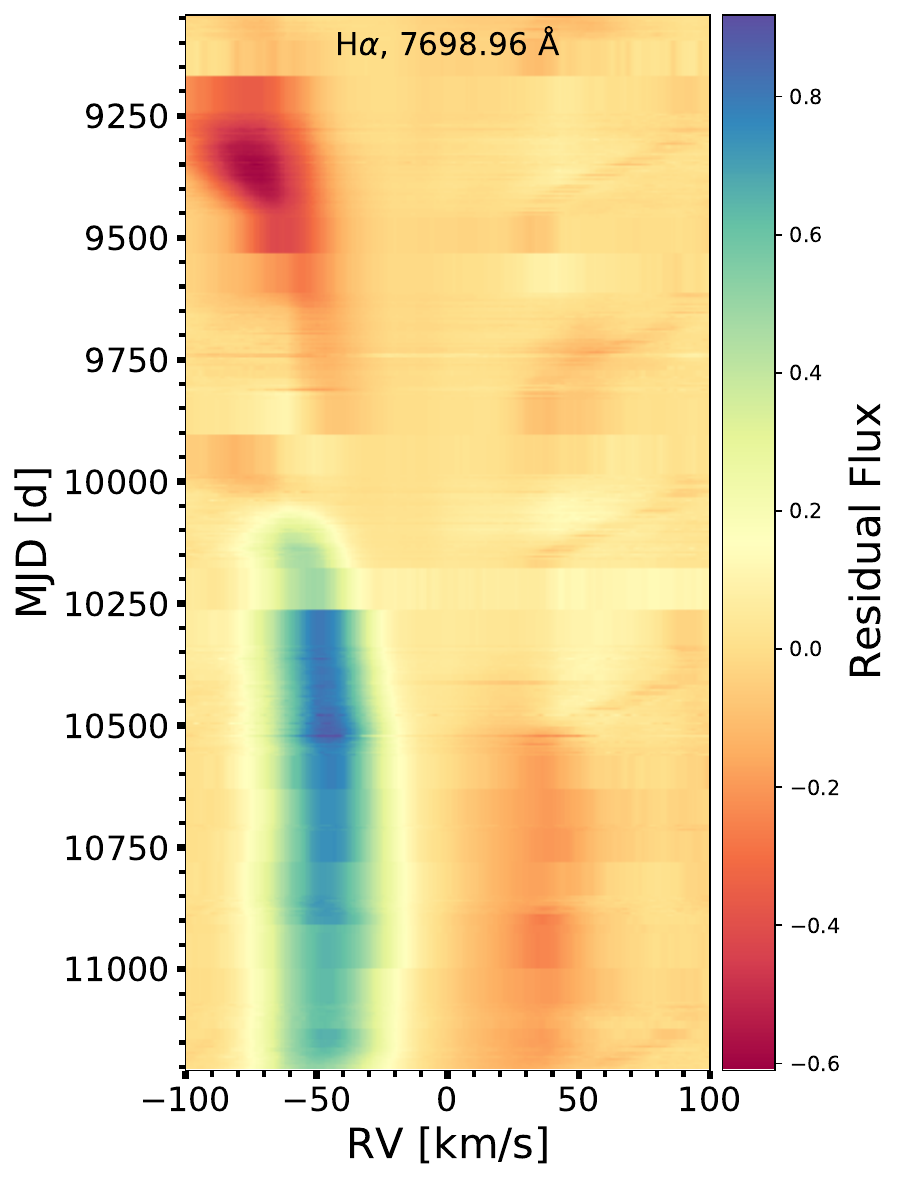}
    \includegraphics[width=0.24\textwidth, keepaspectratio]{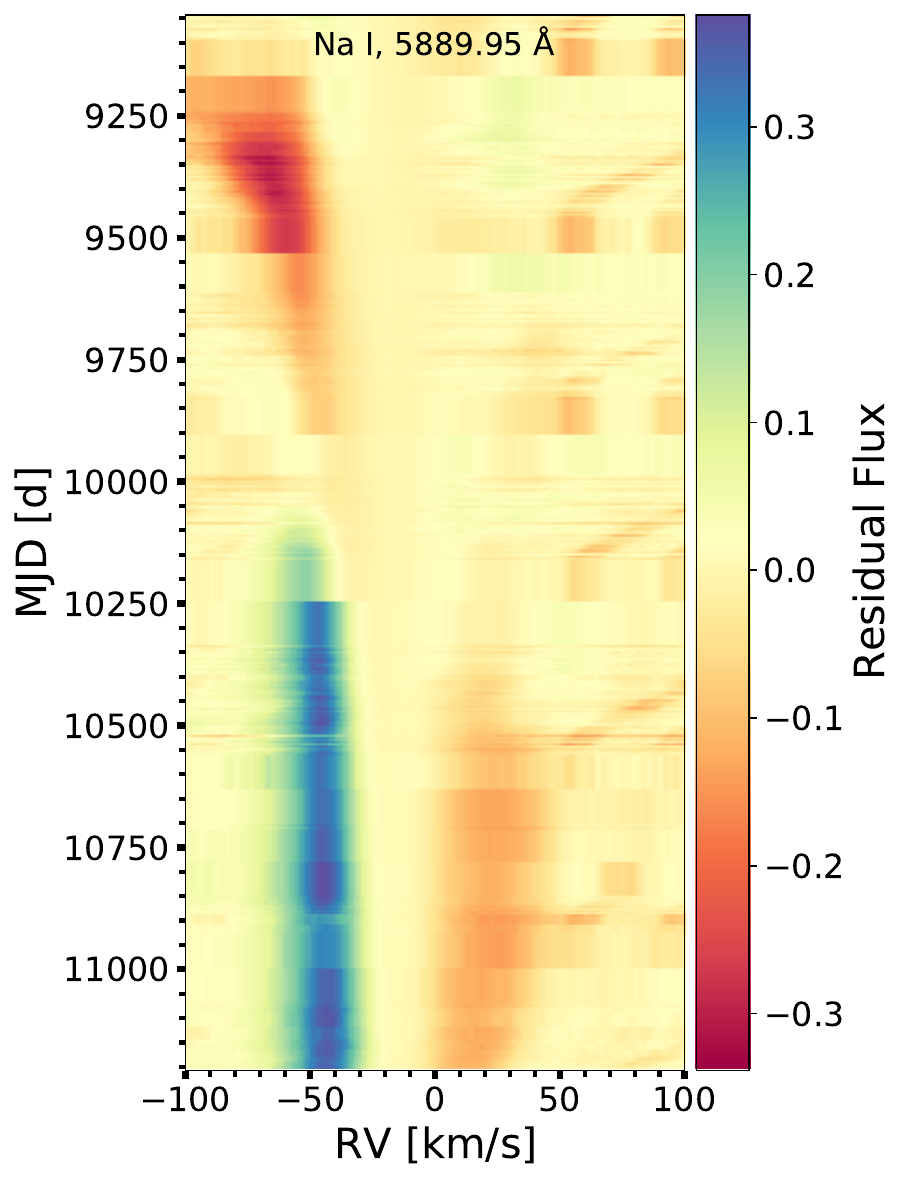}
    \includegraphics[width=0.24\textwidth, keepaspectratio]{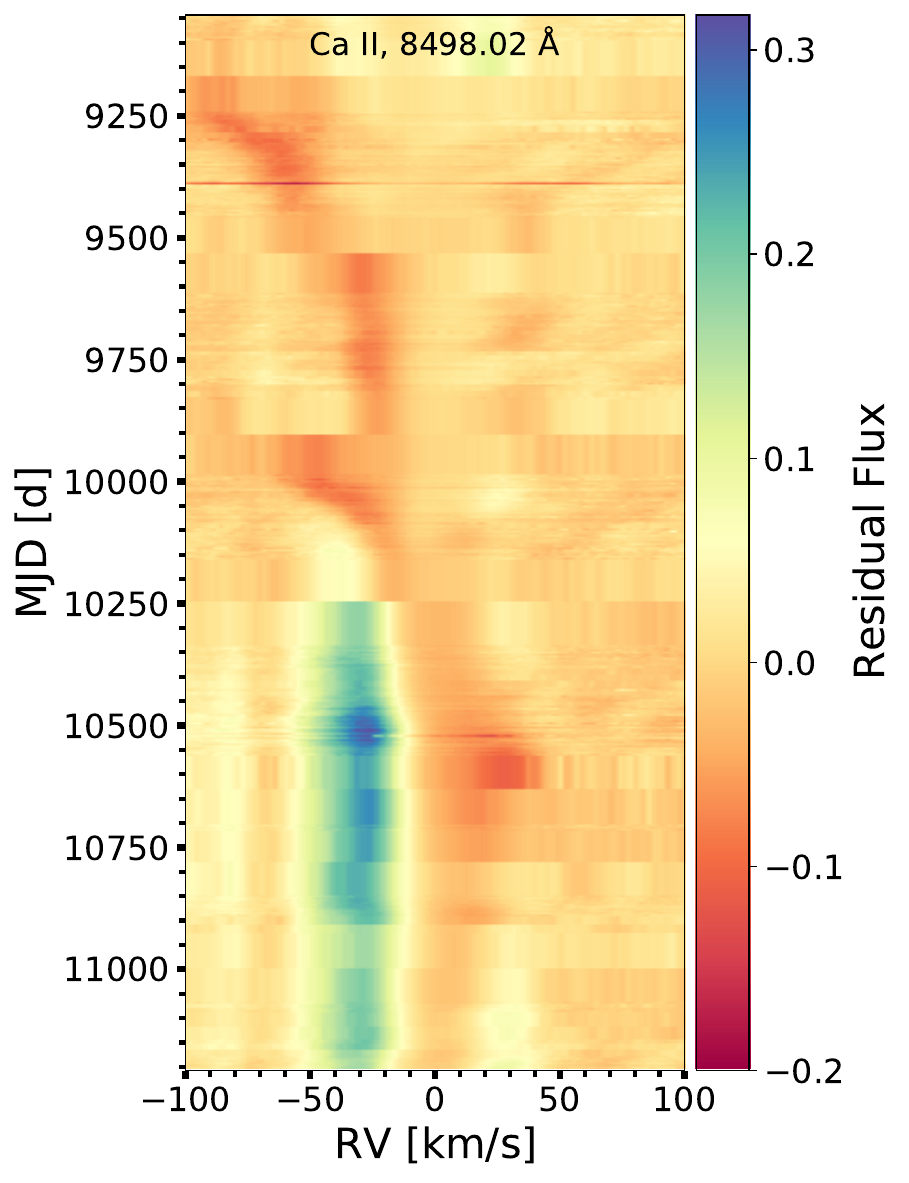}
    \caption{
    Dynamical spectra of Antares (after subtracting the mean spectrum, see Fig. \ref{fig:res_appendix}) for transitions from Figs. \ref{fig:balmer_alpha} and \ref{fig:antares_spectra}, showing excess absorption and emission relative to the mean spectrum: H$\alpha$, H$\beta$, H$\gamma$, \ion{Na}{i} doublet, \ion{K}{i} doublet, and \ion{Ca}{ii} triplet. These lines show a blue-shifted absorption (red color) for roughly half of the orbit following the transit, and a blue-shifted emission (blue color) component following the periastron. All lines should show the emergence of a blue-shifted emission component at periastron.}
    \label{fig:res}
\end{figure}

The variability of Betelgeuse is shown in Fig. \ref{fig:betelgeuse_spectra}, which appears to suggest a similar emission variability to Antares, but much weaker, while the strong variable absorption component is missing. 
Other plots show additional chromospheric lines of Antares, namely the spectral variability in Figs. \ref{fig:antares_spectra}, the residual spectrum of H$\alpha$ in Fig. \ref{fig:res_appendix}, and the dynamical spectra in Fig\ref{fig:res}. 

In this work, we also used additional high-resolution spectra of Antares covering 2011-2021 from the High Efficiency and Resolution Mercator Echelle Spectrograph \citep[HERMES, ][]{hermes26}, publicly available from the HERMES Archive Web Interface\footnote{\url{https://mercatorvo.ster.kuleuven.be/hermes/q/web/form}}. These spectra are shown in the lower panel of Fig. \ref{fig:balmer_alpha} together with STELLA, demonstrating that the same H$\alpha$ variability repeats every LSP cycle.

We also note that $\alpha$ Sco B is surrounded by an emission nebula. While this nebula is formed due to the ionization of the distant circumstellar environment of the RSG by the B companion at a separation of $\sim 150$ RSG radii, it does not affect the chromosphere of Antares \citep{harper26}. 
In any case, the clear dependency of the chromospheric lines on the orbital phase of Aa+Ab shows it is intrinsic to the inner system. 

\FloatBarrier
\clearpage

\section{Period analysis}
\label{chapter:pulsations}

\begin{figure}[thbp]
\centering
    \includegraphics[width=0.5\textwidth, keepaspectratio]{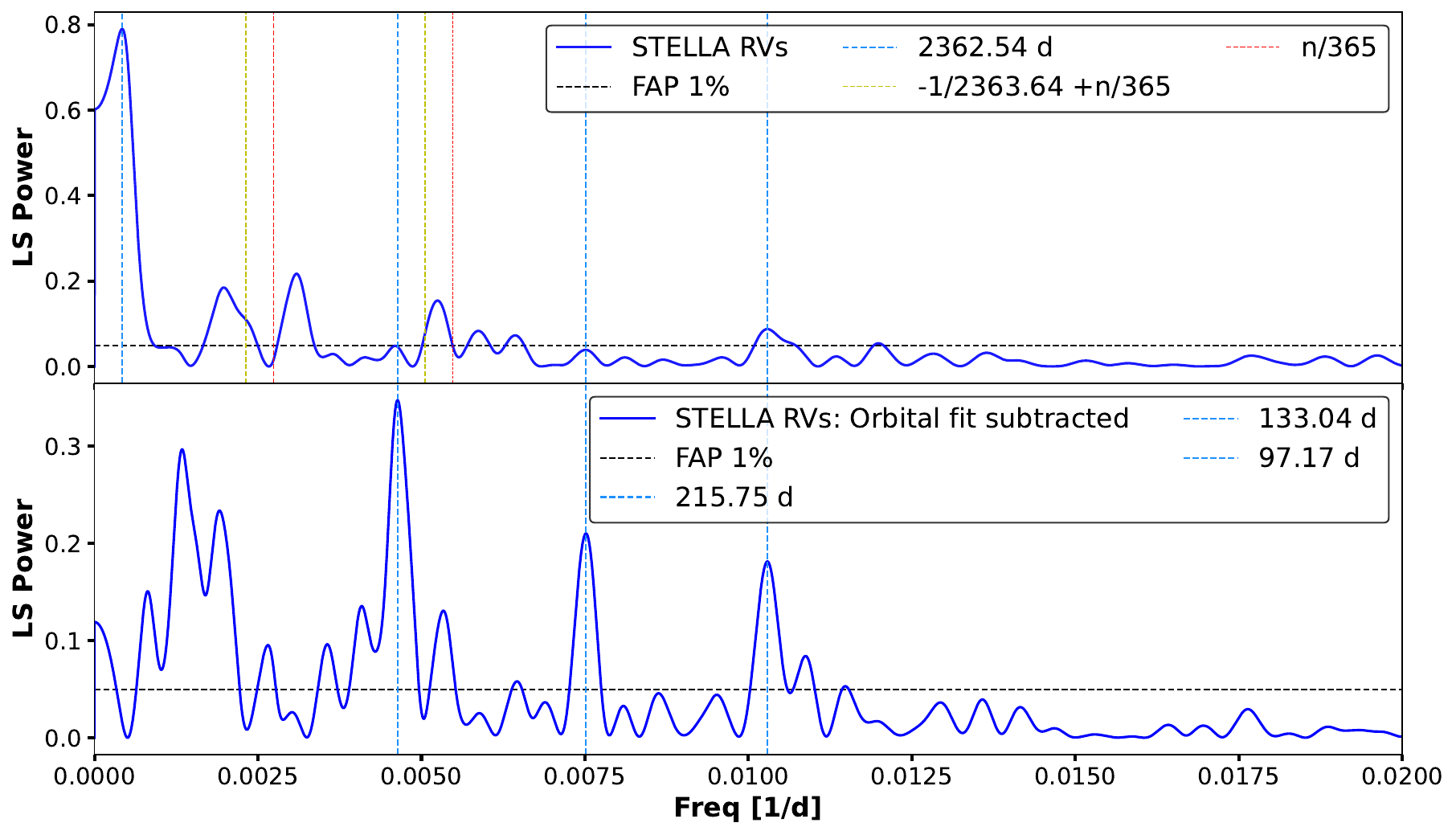}
    \caption{Lomb-Scargle (LS) periodogram based on high-cadence STELLA RV data. {\em Upper panel:} Original data, with LSP and yearly aliases highlighted (yellow and red dashed lines). {\em Lower panel:} LSP (orbital fit) subtracted. False Alarm Probability (FAP) of 1 $\%$ (dashed black lines) is shown for both plots. Dominant periods are highlighted (blue dashed lines).
    }
    \label{fig:periods}
\end{figure}

To perform period analysis in the high-cadence STELLA RV data, we used the Lomb-Scargle periodogram in the \texttt{astropy} package \citep{astropy}. The periodogram is dominated by the LSP signal of $P\sim 2363 \: \rm d$, while the detection of shorter periods is polluted by aliasing (see the upper panel in Fig. \ref{fig:periods}).

Therefore, to perform the analysis of shorter periods, we first subtract the LSP signal from the measured RVs. For that purpose, we use the orbital fit from Appendix \ref{chapter:orbit}. After subtracting the orbital velocity (see the lower panel in Fig. \ref{fig:periods}), clear periods of $216 \pm 13 \: \rm d$, $133 \pm 11 \: \rm d$, and $97 \pm  2 \: \rm d$ are detected, which were also present before subtraction, but with weaker power. The measured RVs show maxima/minima timings between $\sim 70 $ and $\sim 120$ d (see Fig. \ref{fig:rvs}), thus, the two shorter periods can be clearly associated with the pulsation modes of Antares, while the longest period is not clearly visible in the RV data (partly due to the seasonal gaps). Most likely, these three periods represent the fundamental mode, first overtone, and second overtone (see pulsation models from \citealt{guo02, joyce20}), while the higher overtones appear as the main pulsation modes. Photometric data available from AAVSO are not sampled densely and accurately enough to search for these short pulsations \citep{kiss06, marici25}, but the preliminary analysis of high-cadence SMEI data \citep{lelkes26} gives similar periods as we determined.
The longer periods ($> 300 \: \rm d$) change between the datasets and are likely affected by the yearly aliasing or residuals from the LSP subtraction. The period uncertainties were determined from the FWHM of a Lorentzian fit to the peak. 


\section{Orbital fit}
\label{chapter:orbit}

\begin{figure}[t]
\centering
    \includegraphics[width=0.5\textwidth, keepaspectratio]{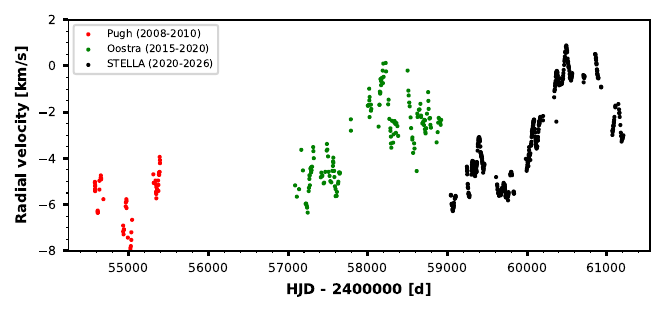}
    
    \caption{
    STELLA RVs and archival data from \citet{pugh13b} and \citet{oostra24}.
    }
    \label{fig:rvs_archival}
\end{figure}

\begin{figure*}[thbp]
\centering
    \includegraphics[width=1\textwidth, keepaspectratio]{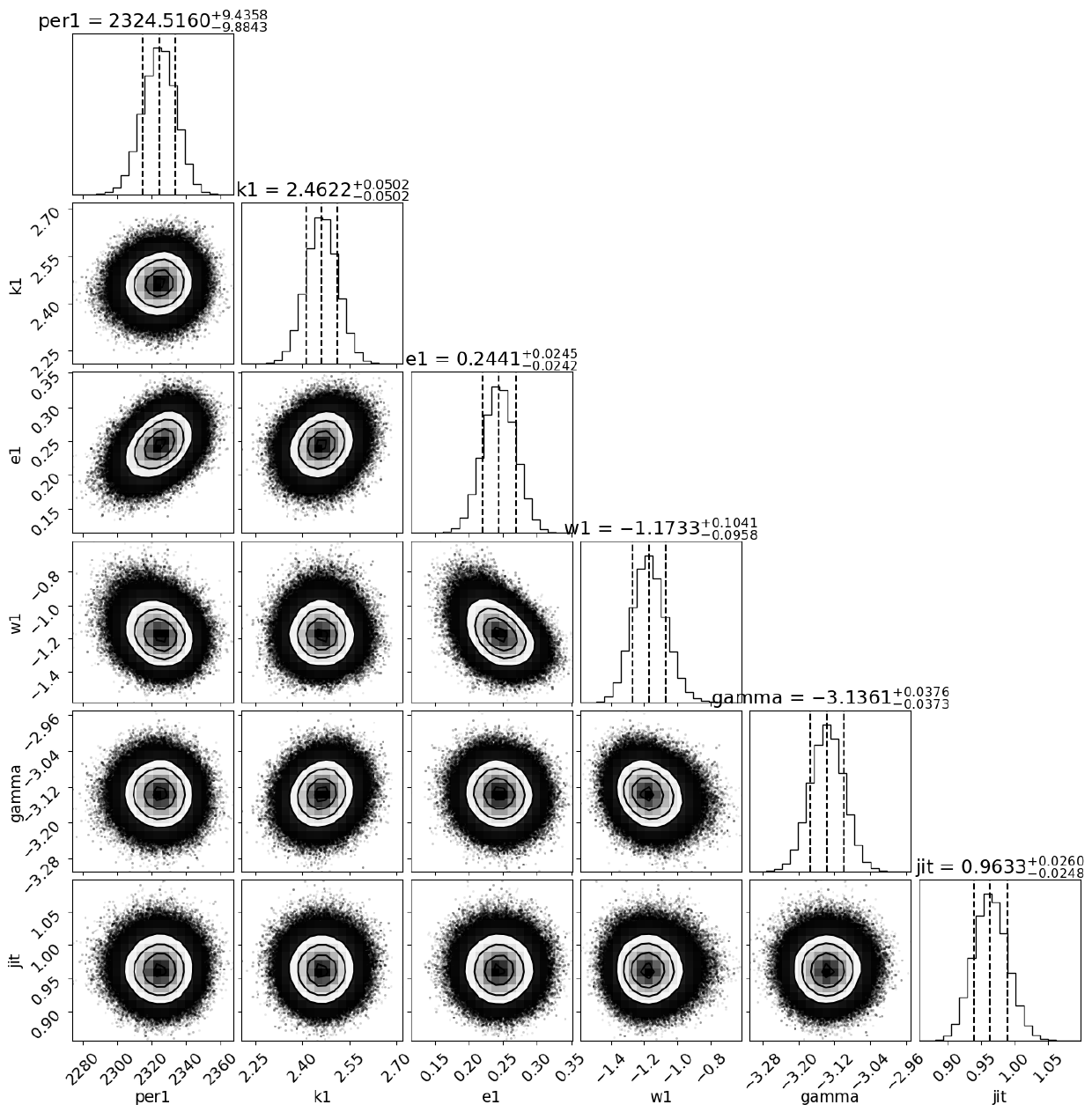}
    \caption{
    Orbital parameter probability distribution using an MCMC corner plot in \texttt{RadVel}. From bottom left to bottom right: orbital period $P$ in d, velocity amplitude $K$ in  $\: \rm km \, s ^{-1}$, eccentricity $e$, argument of periastron $\omega$ in rad, systemic velocity $\gamma$ in $\: \rm km \, s ^{-1}$, and RV jitter in $\: \rm km \, s ^{-1}$.}
    \label{fig:emcee}
\end{figure*}

We carried out a preliminary orbit estimation, for which we included RV data from \citet{pugh13} and \citet{oostra24} for a joint LSP fit (see Fig. \ref{fig:rvs_archival}). To fit the input RV data with a Keplerian binary model, we used the \texttt{RadVel} package \citep{fulton18}, which uses maximum a posteriori optimization and computes robust confidence intervals by sampling the posterior probability density via Markov Chain Monte Carlo \citep[MCMC,][]{foreman13}. We fitted both a circular orbit and an eccentric orbit. We left all parameters free, but used our determined LSP period and the parameters from \citet{pugh13} as starting values. The eccentric solution improved the maximum log-likelihood $\Delta \ln \mathcal{L}$ by 52.87 (\(\ln \mathcal{L}_{\text{ecc}} = -1006.59\) versus \(\ln \mathcal{L}_{\text{circ}} = -1059.46\)). Therefore, the eccentric solution is clearly favored, and we adopt it as our fiducial orbital model for this paper.
The package also includes an RV jitter parameter, which in our case represents the large-scale, semi-regular pulsations. We list the obtained parameters of the eccentric solution in Table \ref{table:table_params} and show the parameter probability distribution using MCMC in Fig. \ref{fig:emcee}.



\begin{table}[htbp]
        \centering
        \caption{Determined orbital parameters} 
        \label{table:table_params} 
        \setlength{\extrarowheight}{4pt}
        \begin{tabular}{ccc}
\hline\hline
\text{Parameter} & \text{Value} & \text{Unit}\\
\hline
$P $ & $2324.5^{+9.4}_{-9.9}$ & $\: \rm d$  \\ 
$\rm MJD_{periastron} $ & $60219.0^{+32.6}_{-33.1}$ & $\: \rm d$  \\ 
$K_1$ & $2.46^{+0.05}_{-0.05}$ & $\: \rm km \, s ^{-1}$  \\ 
$\gamma$ & $-3.13^{+0.04}_{-0.04}$ & $\: \rm km \, s ^{-1}$  \\ 
$e$ & $0.24^{+0.02}_{-0.02}$ &  \\ 
$\omega$ & $-67.2^{+6.0}_{-5.5}$  & $\: \rm \deg$  \\ 
RV jitter & $0.96^{+0.03}_{-0.02}$ & $\: \rm km \, s ^{-1}$  \\ 
\hline
$a_1 \sin (i)$ & $0.51 \pm 0.01$  & $ \rm au$  \\ 
$f(M)$ & $0.0033  \pm 0.0002$ &  $\rm M_\odot$ \\ 
\hline
for $M_{\rm 1} = 10 \: \rm M_\odot $ &   & \\ 
$M_{\rm 2} \sin(i) $& $ \sim 0.72 \pm 0.02$ & $\: \rm M_\odot $ \\ 
\hline
for $M_{\rm 1} = 15 \: \rm M_\odot $ &   & \\ 
$M_{\rm 2} \sin(i) $& $ \sim  0.94 \pm 0.02 $ & $\: \rm M_\odot $ \\ 

        \hline
        \end{tabular}
\tablefoot{Listed are orbital period $P$, velocity amplitude $K$, eccentricity $e$, argument of periastron $\omega$, systemic velocity $\gamma$, RV jitter, minimum semi-major axis of the primary $a_1 \sin (i)$, mass function $f(M)$, and the minimum mass of the companion $M_{\rm 2} \sin(i)$.}   
\end{table}


\end{appendix}
\end{document}